# Development and performance evaluation of a compact atom spin gyroscope

**SANG HYUK HONG,[1] SANGKYUNG LEE,[1] SIN HYUK YIM,[1,*] SANG RAE YEO,[2] SANGMIN LEE,[2] HOON YU,[3] TAEK JEONG,[1] JEONG BIN NAM,[1] DONGKYU KIM,[1] YOUNGHOON LIM,[1]**

*[1] Agency for Defense Development, Daejeon 34186, Republic of Korea*
*[2] MicroInfinity, Daejeon 34186, Republic of Korea*
*[3] Department of Physics and Chemistry, Republic of Korea Air Force Academy, Cheongju, Chungbuk 28187, Republic of Korea*
** seamouse@add.re.kr*

**Abstract:** We describe the fabrication and performance evaluation of atom spin gyroscope (ASG). Two chip distributed Bragg reflector laser diodes are used for pump and probe beam, respectively. An $^{87}Rb$-$^{129}Xe$-$^{131}Xe$ gas cell, whose outer dimension is 7.5 mm, is mounted in the center of the two-layered magnetic shields. Flexible printed circuit board-based coil system is fabricated and inserted inside the two-layered magnetic shields. Optical components are glued to a base plate made of Polyetheretherketone material using UV-curable adhesive. Faraday rotation measurement is employed to detect the output of the ASG. Photo-detector and a transimpedance amplifier are integrated in a circuit board. Total volume of the ASG’s head is 93 cc. The signal processing system, implemented on a digital signal processing (DSP) and field-programmable gate array (FPGA) platform, samples the balanced-polarimeter output at 10 MHz, decimates the data to 20 kHz and then to 2 kHz for Xe-channel demodulation, and produces the $^{131}Xe$ phase-tracking gyroscope output at a rate of 500 Hz. The magnetic field defining the quantization axis is stabilized by a digital proportional-integral-derivative controller driven by the combined lock-in outputs of $^{129}Xe$ and $^{131}Xe$ at a 100 Hz update rate. The Allan deviation of the ASG output reaches 0.023 deg/h at 16000 s of integration time. The measured scale factor is $0.9516 \pm 0.0026$ for applied rotation rates between −300 deg/s and +300 deg/s.

## 1. Introduction

Gyroscope is an inertial sensor that measures the rotation angle or rotation rate [1]. Three-axis gyroscopes and three-axis accelerometers together form an inertial measurement unit (IMU), which is employed for navigation and attitude control. There are many commercially available gyroscopes such as micro-electromechanical system (MEMS) gyroscopes, mechanical gyroscopes, and optical gyroscopes. MEMS gyroscopes adopt vibrating element to detect the motion of a tiny mass due to the Coriolis force [2], achieving the bias stability on the order of a few deg/h [3]. Mechanical gyroscopes include the dynamically tuned gyroscopes (DTGs) and the hemispherical resonator gyroscopes (HRGs) as representative types. DTGs consist of a spinning mass that is mounted on a gimbal suspension [4]. When an external torque is applied, the spinning mass experiences precession. The bias stabilities of the DTGs cover from 0.02 deg/h to 0.6 deg/h [4,5]. Hemispherical resonator gyroscopes (HRGs) employ a hemispherical shell resonator, typically made of fused silica, and measure rotation by tracking the orientation of its standing-wave pattern. High-performance HRGs have demonstrated bias stability on the order of 0.0001 deg/h [6]. Optical gyroscopes, which include ring laser gyroscopes and fiber optic gyroscopes, operate based on the Sagnac effect [7,8]. Optical gyroscopes constitute a major share of the navigation-grade gyroscope market.

Research on atom-based gyroscopes is underway as a next-generation inertial sensing technology. Atom-based gyroscopes are categorized into atom interferometer gyroscopes (AIGs), which employ cold atoms [9,10], and atom spin gyroscopes (ASGs), which operate using atomic vapor cells [11,12]. Stanford University demonstrated AIG using dual atomic beam with a bias stability of <70 μ deg/h [10]. Recently, the China Space Station reported the operation of AIG in space [13]. Rotation was measured using a point-source cold atom cloud and spatial interference fringes under a microgravity environment. Although AIGs have shown significant improvements and hold potential as next-generation ultra-high precision gyroscopes, several challenges remain to be addressed, including system complexity and large physical volume. By contrast, ASGs, which utilize the frequency of atomic spin precession, known as the Larmor frequency [14], are considered more practical for navigation application [15]. When dual noble gas species are employed, the output of the ASG is given by

$$
\begin{aligned}
\omega_1 &= \gamma_1 B_0 + \Omega \, , \\
\omega_2 &= \gamma_2 B_0 - \Omega \, ,
\end{aligned}
\tag{1}
$$

where $\omega$ is the Larmor frequency of the noble gas, $\gamma$ is the gyromagnetic ratio of the nucleus, $B_0$ is the magnetic field to define the quantization axis, $\Omega$ is the rotation rate of the ASG [16]. The subscripts 1 and 2 each indicate a different noble gas. The composite of the two Larmor frequencies leads to the separation of $B_0$ and $\Omega$. Princeton University demonstrated the ASG under the spin exchange relaxation free regime [11,17], providing a bias stability of 0.04 deg/h in a K-$^{3}$He gas cell [11]. Subsequently, they improved the performance of the ASG by using the free-precession in-the-dark Ramsey method in a Rb-$^{3}$He-$^{129}$Xe gas cell [18]. Walker group operated the ASG by adopting synchronous spin-exchange optical pumping in a Rb-$^{129}$Xe-$^{131}$Xe gas cell [19,20]. Two electro-optic modulators changed the polarization of the pump beam to suppress the Fermi contact field broadening [19]. In [21], the frequency response of closed-loop ASG using a Rb-Xe gas cell were studied for Proportional and Integral parameters. Beihang University employed liquid crystal variable retarder to control the electron spin polarization stability of an ASG using a K-Rb-$^{21}$Ne gas cell [22]. The Allan deviation indicated a bias stability of 0.006 deg/h. Northrop Grumman developed a prototype ASG in a hermetically sealed package with a volume of 10 cc [23]. Bias stability and scale factor are 0.02 deg/h and 0.998592(4 ppm), respectively.

In this article, we present the fabrication and performance evaluation of the ASG. The physical part of the ASG has a total volume of 93 cc and contains two distributed Bragg reflector (DBR) laser diodes (LDs) on an electrical board with several feedthroughs, optical components for laser beam alignment, an $^{87}$Rb-$^{129}$Xe-$^{131}$Xe gas cell, polyimide film heaters for temperature control, flexible printed-circuit board (FPCB) based coil systems, Faraday rotation detection components with a trans-impedance amplifier, and a two-layer magnetic shield. In the closed-loop signal-processing chain, the balanced-polarimeter output is sampled at 10 MHz, decimated through 20 kHz and 2 kHz streams, and used by a phase-locked loop (PLL) to track the phase of $^{131}$Xe relative to a stable local oscillator at a gyroscope output rate to 500 Hz. The bias field is stabilized independently by a 100 Hz digital proportional-integral-derivative (PID) loop using the combined $^{129}$Xe and $^{131}$Xe lock-in-amplifier outputs. The Allan deviation of our ASG reaches 0.023 deg/h at integration time of 16000 s. The scale factor under ±300 deg/s input rate is 0.9516 ± 0.0026. We discuss the possibility of reducing the physical volume and improving the performance of the ASG.

## 2. Fabrication of atom spin gyroscope

Figure 1 shows a conceptual diagram of the ASG. It consists of the following two main parts: (1) a physical part, (2) electronics and a signal processing part.

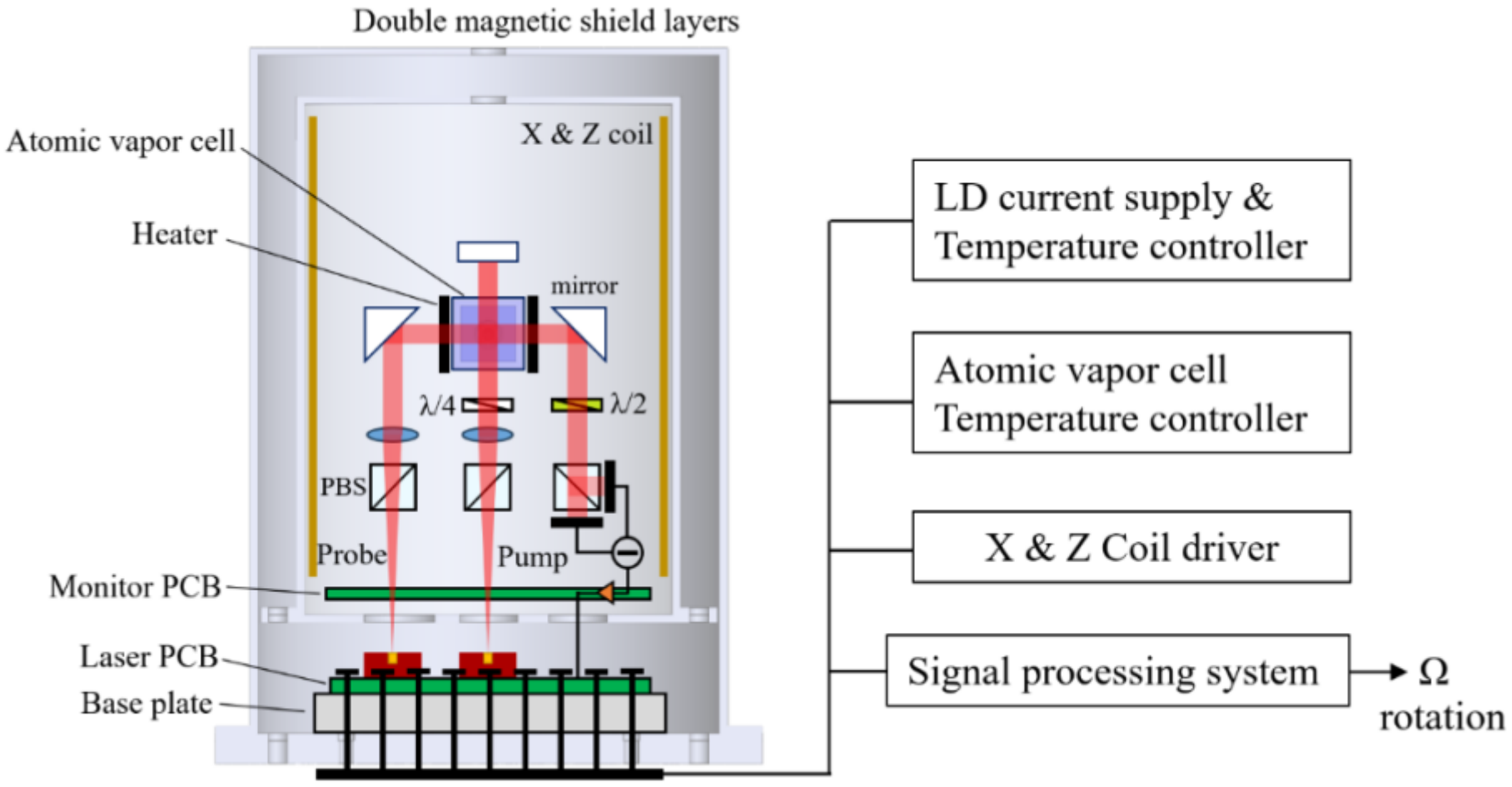

Figure 1. Schematic diagram of the atom spin gyroscope. Physical part is composed of a magnetic shield, magnetic coils, atomic vapor cell, optical components, and two laser diodes. Electronics part contain a laser diode current supply, laser diode temperature controller, atomic vapor cell temperature controller, coil driver, and a signal processing part with lock-in amplifier. PBS: polarization beam splitter, $\lambda/4$: quarter wave plate, $\lambda/2$: half wave plate.

### *2.1 Physical part*

Two chip DBR LDs (794.978DBRH-L-CS, Photodigm), one is for the pump beam to polarize the electron spin of $^{87}Rb$ atoms and another is for the probe beam to read out the precessions of noble gases, are mounted on a base plate. Thermistors are glued on the top surface of the DBR LDs and thermo-electric coolers (TECs) are inserted between the DBR LDs and the base plate. Twelve contact points from the DBR LDs, thermistors, and TECs are wire-bonded to an electrical board, the laser PCB, which is located on the base plate. The base plate contains 18 feedthroughs for external connections, which are wire-bonded to the electrical board with a printed circuit. Glass paste is used to fix the feedthroughs in the base plate, providing electrical insulation. Three prisms for beam alignment are attached to the base plate using UV-curable adhesive. The diameter and the thickness of the base plate are 28 mm and 5 mm as shown in Fig. 2(a), respectively. All components were selected to be low magnetic field generation.

Fig. 2(b) is a printed circuit board of photo detectors and trans-impedance amplifier, monitor PCB. The power line of $\pm 15$ V is applied to the board. There are five photo detectors on the board: two for the probe and the pump beam’s power monitoring, two for Faraday rotation measurement, and one for monitoring the pump beam’s attenuation through the atomic vapor cell. This monitor PCB with photo detectors and the electrical board is connected to the laser PCB by a flexible circuit board.

The pump beam, resonant to the D1 transition of $^{87}Rb$, goes through a half wave plate (HWP) and a polarization beam splitter (PBS) whose dimension is $5 \times 5 \times 5$ $mm^3$. The pump beam is aligned to the center hole of the photo detector layer and optical components layer. A quarter wave plate (QWP) defines the circular polarization of the pump beam before entering the Rb-Xe gas cell. The probe beam, off-resonant to the D1 transition of $^{87}Rb$, passes through the side hole of each layer. A PBS makes the polarization of the probe beam linear. The optical components layer is described in Fig. 2(c).

The cubic $^{87}Rb$-$^{129}Xe$-$^{131}Xe$ gas cell has an outer edge length of 7.5 mm and an inner edge length of 5.5 mm. The cell is filled with 12 Torr of $^{129}Xe$, 48 Torr of $^{131}Xe$, 30 Torr of $H_2$, and 250 Torr of $N_2$ [24], and is located at the center of the inner layer of the magnetic shield. A PT1000 (NB-PTCO-164, TE Connectivity) temperature sensor and polymer heaters are employed to control the temperature of the Rb-Xe gas cell at 110 °C. The heaters have a magnetic-field-canceling design using double-layer current loops with opposing directions [25].

$\vec{B}$ for operating the ASG is generated by multiple wires patterned on FPCB, which is rolled into cylindrical shape with a radius of 15.3 mm. To achieve a uniform $B_z$ field within the magnetic shield, the wire pattern is optimized using a genetic algorithm, while the $B_x$ and $B_y$ fields are generated by a single pair of saddle-shaped wire patterns. The coil produces 408 μT/A for $B_z$ field, 78 μT/A for $B_x$ and $B_y$ field, and the gradient of $B_z$ around our atomic cell is measured to 0.098 nT/mm/μT [26].

The magnetic shield consists of a two-layered cylindrical μ-metal with a thickness of 0.7 mm. The inner shield has an inner diameter of 30.9 mm and a height of 50.5 mm. At the base of the cylindrical shield, two apertures of 5 mm diameter are used for the pump and probe beams, and one aperture of 6 mm diameter is provided for electrical connections. The magnetic field coil placed inside the magnetic shield is designed considering the perturbations induced by all apertures. The outer shield, with an outer diameter of 40.3 mm and a height of 68.4 mm, is designed to enclose the entire physics package including the laser components. The two-layered μ-metal configuration provides a simulated magnetic field attenuation of approximately 100 dB. When whole components are assembled, the volume of the ASG’s head is 93 cc.

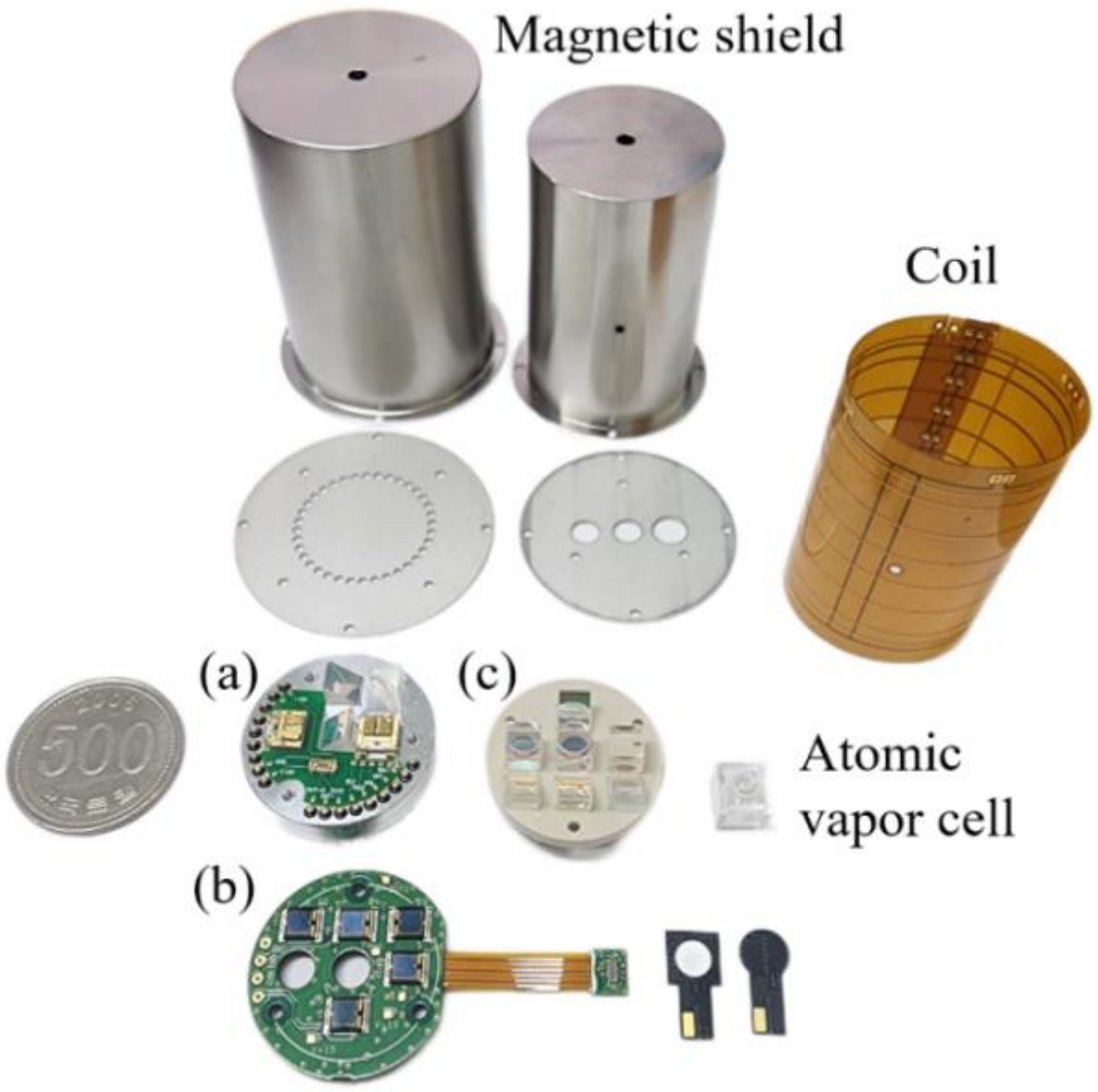

Figure 2. Atom spin gyroscope components with a KRW 500 coin (26.50 mm diameter) for size comparison. (a) Laser PCB on the base plate including laser source and electrical feedthroughs. (b) Monitor PCB with photo detectors and trans-impedance amplifier. (c) Optical components layer with polarization beam splitters and wave plates.

## *2.2 Electronics part*

The electronics part comprises the injection current generation and the temperature control for two DBR LDs, the $\vec{B}$ coil driver circuit, the temperature stabilization of the Rb-Xe gas cell, and the photodetection signal acquisition as shown in Fig. 3.

The driver circuits for two DBR LDs are implemented as low-noise, low-drift precision current sources by employing a current pump circuit, ensuring high stability and accuracy of the injection current. PID control-based driver circuits for the TECs are implemented to stabilize the temperature of the DBR LDs. The driver circuits for the magnetic field generate signals for both the $B_z$ coil and the $B_xB_y$ coils, respectively. The $B_xB_y$ coil signals provide currents in the frequency range of tens to hundreds of Hz, corresponding to the Larmor frequency band of Xenon. The alternating current (AC) signals are generated using a digital-to-analog converter (DAC) driven by a direct digital synthesizer based on the FPGA, and the resulting signals are driven by a current pump circuit. In contrast, the $B_z$ coil supplies current composed of a direct current (DC) for the $B_0$ combined with an AC signal in the several hundred kHz range, corresponding to the Larmor frequency band of rubidium. The DC current is precisely controlled using an 18-bit DAC with a resolution of 400 nA. The temperature control circuit of the Rb-Xe gas cell is based on a PID control algorithm and employs AC voltage source, generated using a DDS. The AC signal is amplified and supplied to the heaters through a power operational amplifier (LT1201, Analog Devices). The heaters are driven by a 1.5 MHz signal, and the resulting magnetic field is sufficiently detuned from the operating frequency range of the ASG to prevent interference. A voltage reference (LM4132, Texas) is implemented, achieving a temperature stability with a standard deviation of 0.06 °C. The photodetection signal acquisition section consists of a transimpedance amplifier, low-noise buffer, and a three-stage second-order Butterworth low-pass filter with a cutoff frequency of 400 kHz, converting low-level photocurrent into a low-noise voltage output. The measured signal is digitized through an analog-to-digital converter (ADC) at a sampling rate of 10 MHz.

During the design of the electronics part, components with low temperature coefficients, such as precision resistors, low-drift operational amplifiers, and temperature-stable voltage references, are selected to ensure long-term output stability and minimize sensitivity to temperature variations.

The signals acquired from the electronics part are digitized by the high-speed ADC and then processed in real time by the FPGA (Artix series, Xilinx). The processing includes decimation, signal mixing, and finite-impulse-response (FIR) filtering on data. The DSP (C66X series, TEXAS INSTRUMENTS) operating at a 1 GHz clock executes several algorithms such as the temperature control of the Rb-Xe gas cell, a PLL, variable FIR filtering, rotation estimation, and $B_z$ field stabilization.

The analog circuits are physically separated by function in order to minimize noise propagation through the ground plane. The analog and digital ground are fully isolated, without any direct electrical connection. Separate DC-DC converters are used for the analog and digital power supplies to reduce mutual interference. To mitigate noise intrusion and avoid ground potential differences, signal isolators (ADUM1446, Analog Devices) are implemented on the communication lines linking the digital and analog electronics parts.

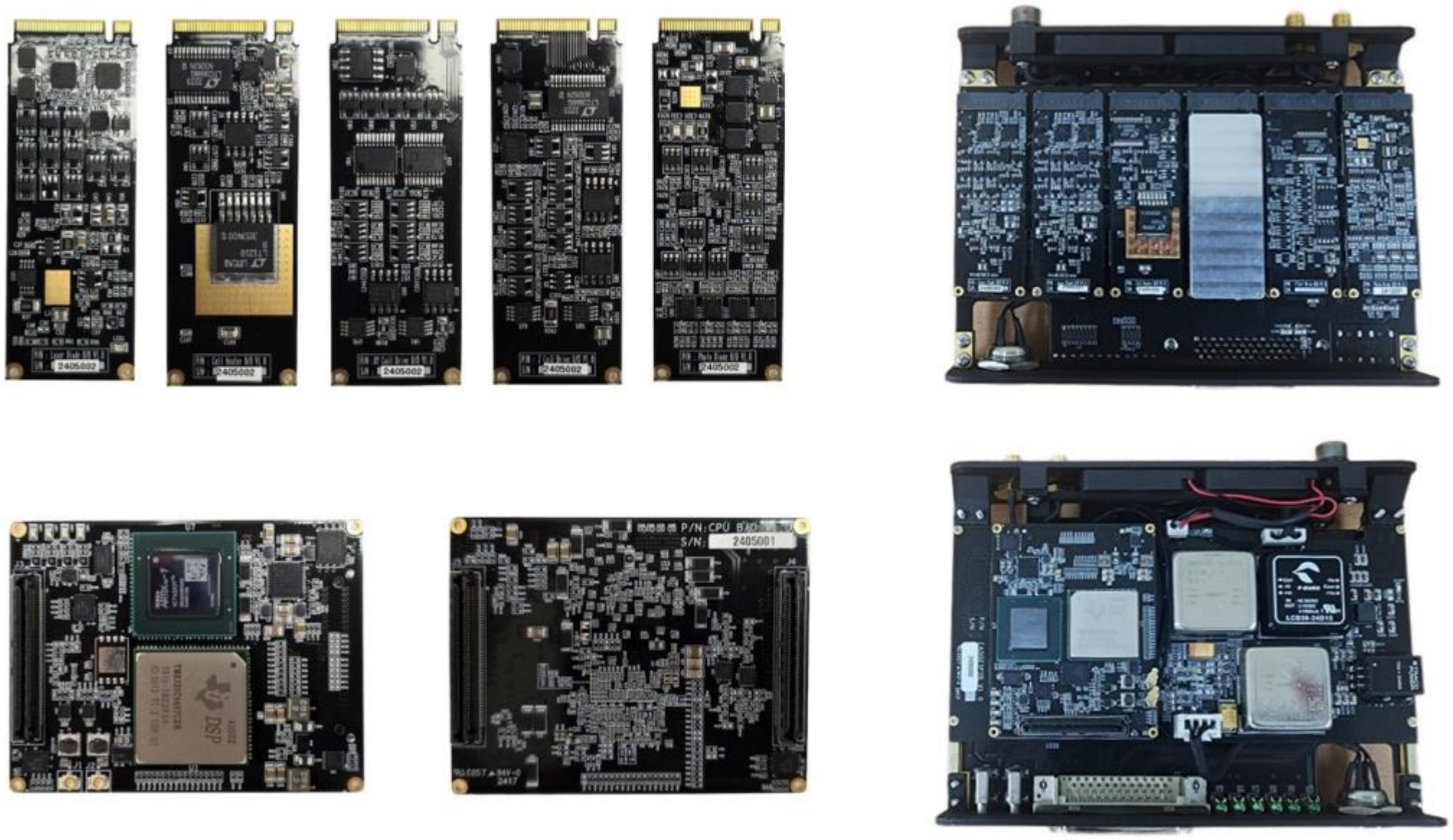

Figure 3. The atom spin gyroscope electronics part consists of printed circuit boards for the control boards and central processing unit (left), integration of the control boards and signal processing unit (right).

The fully assembled atom spin gyroscope is shown in Fig. 4. The physical part is secured to the aluminum plate through the coupling of feedthroughs and a connector, as this configuration allows the physical and electronics parts to be repeatedly connected and disconnected during the optimization process without risking damage to the physical unit. In the present prototype, the x-, y-, and z-coil connections are routed through the top aperture of the magnetic shield to facilitate experimental adjustments. The control board and signal processing board are all integrated into the black box located on the right side of the Fig. 4, with dimensions of $17.8 \times 11.0 \times 4.5$ $cm^3$.

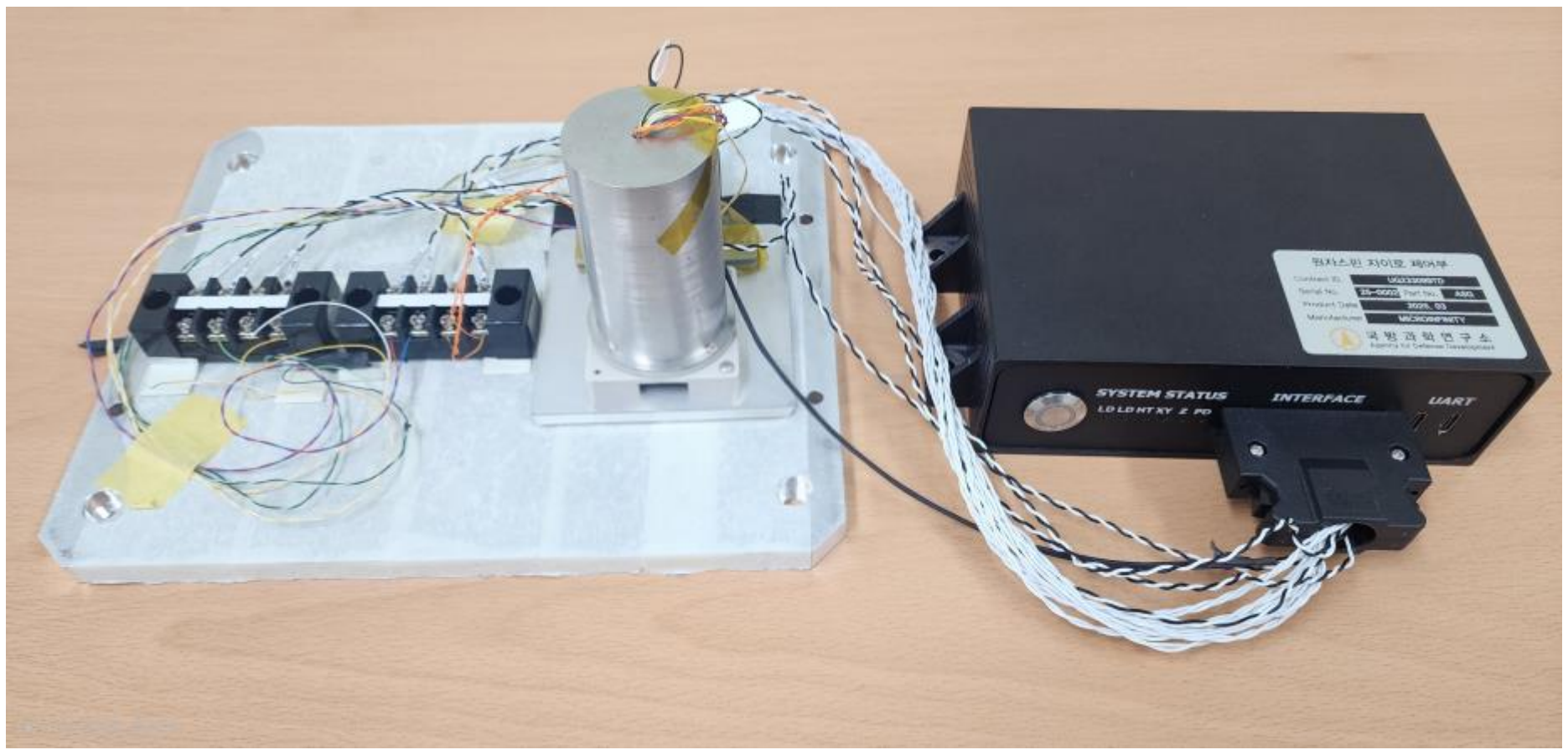

Figure 4. Photograph of fully assembled atom spin gyroscope showing physical part (left) and electronics part(right).

## 3. Performance evaluation of the atom spin gyroscope

The operating principles and performance evaluation of the ASGs are described below. A circularly polarized pump beam (wavelength tuned to the Rb $D_1$ line at 795 nm, injection current 87 mA) polarizes the $^{87}Rb$ electron spins along the bias-field axis through optical pumping, and spin-exchange collisions transfer this polarization to the $^{129}Xe$ and $^{131}Xe$ nuclei [27]. A DC bias field $B_0$ =33.98 μT is applied along the z-axis, and weak transverse AC fields (amplitude 15.6 nT) near the Xe Larmor frequencies drive coherent nuclear precession. The bias field is parametrically modulated at the $^{87}Rb$ Larmor frequency with a modulation amplitude of 34 μT so that the alkali response becomes selectively sensitive to the Xe-induced transverse field [28]. The precessing Xe magnetization is coupled back to the Rb ensemble through the Fermi-contact interaction [29] and is read out by optical Faraday rotation of a linearly polarized probe beam (wavelength far-detuned from the Rb $D_1$ line, injection current 98 mA) using balanced polarimetry [30]. A detailed signal model for the dual-species NMR readout is given in Refs. [31,32].

The rotation signal is obtained from the phase evolution of the $^{131}Xe$ precession. A PLL tracks the phase of the $^{131}Xe$ signal relative to a stable local oscillator referenced to the $^{131}Xe$ Larmor frequency at the bias field. A nonzero rotation changes the accumulated phase relative to this reference, and the phase increment, $\Delta\varphi$, over each output interval $T_g$=2 ms for the 500 Hz output stream is converted to a rotation rate as $\Omega = \Delta\varphi/(K_\varphi T_g)$, where $K_\varphi$ is the phase-to-rotation scale factor of the ASG.

The signal-processing chain is implemented digitally on a DSP/FPGA platform. The balanced-polarimeter output is sampled at 10 MHz and first decimated to a 20 kHz stream through a low-pass filter that suppresses the residual $^{87}Rb$ Larmor frequency component near the parametric-modulation frequency. A second low-pass filter further reduces the rate to 2 kHz, which is the internal update rate of the Xe-channel demodulation. The PLL acting on the $^{131}Xe$ channel then produces a rotation estimate at 500 Hz. Bias-field stabilization is handled on a separate channel. The combined lock-in outputs of $^{129}Xe$ and $^{131}Xe$ are used to form a magnetic-field error signal, which is fed to a digital proportional–integral–derivative (PID) controller driving the bias coil at a 100 Hz update rate.

The Allan deviation provides a comprehensive measure of gyroscope stability. As shown in Fig. 5, the Allan deviation of the ASG decreases to a minimum of 0.023°/h at an averaging time of 16,000 s. The approximately $1/\tau$ dependence suggests the dominance of white phase noise, making it difficult to clearly identify the angle random walk (ARW) and bias instability characteristics.

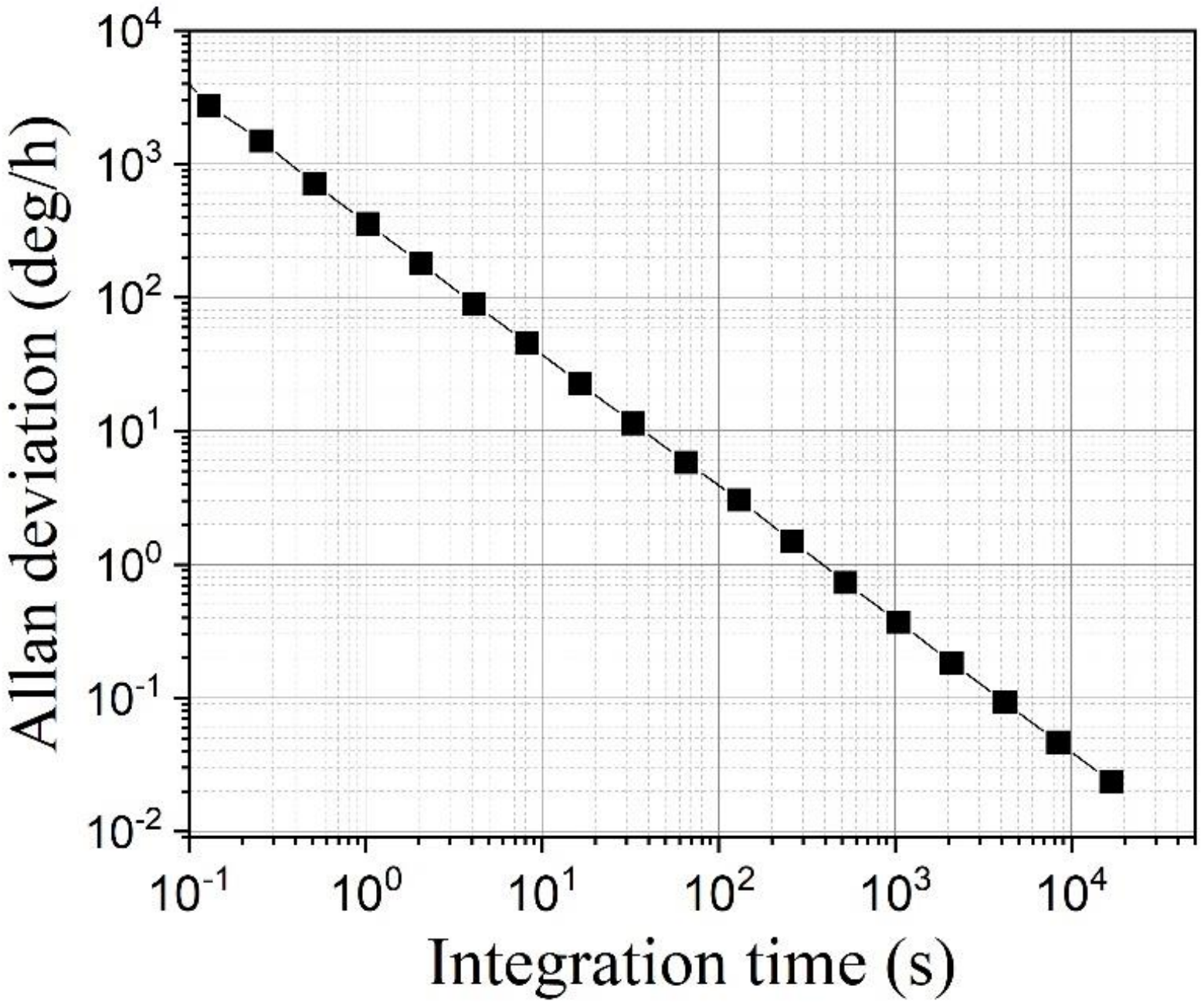

Figure 5. Allan deviation of the closed-loop ASG output

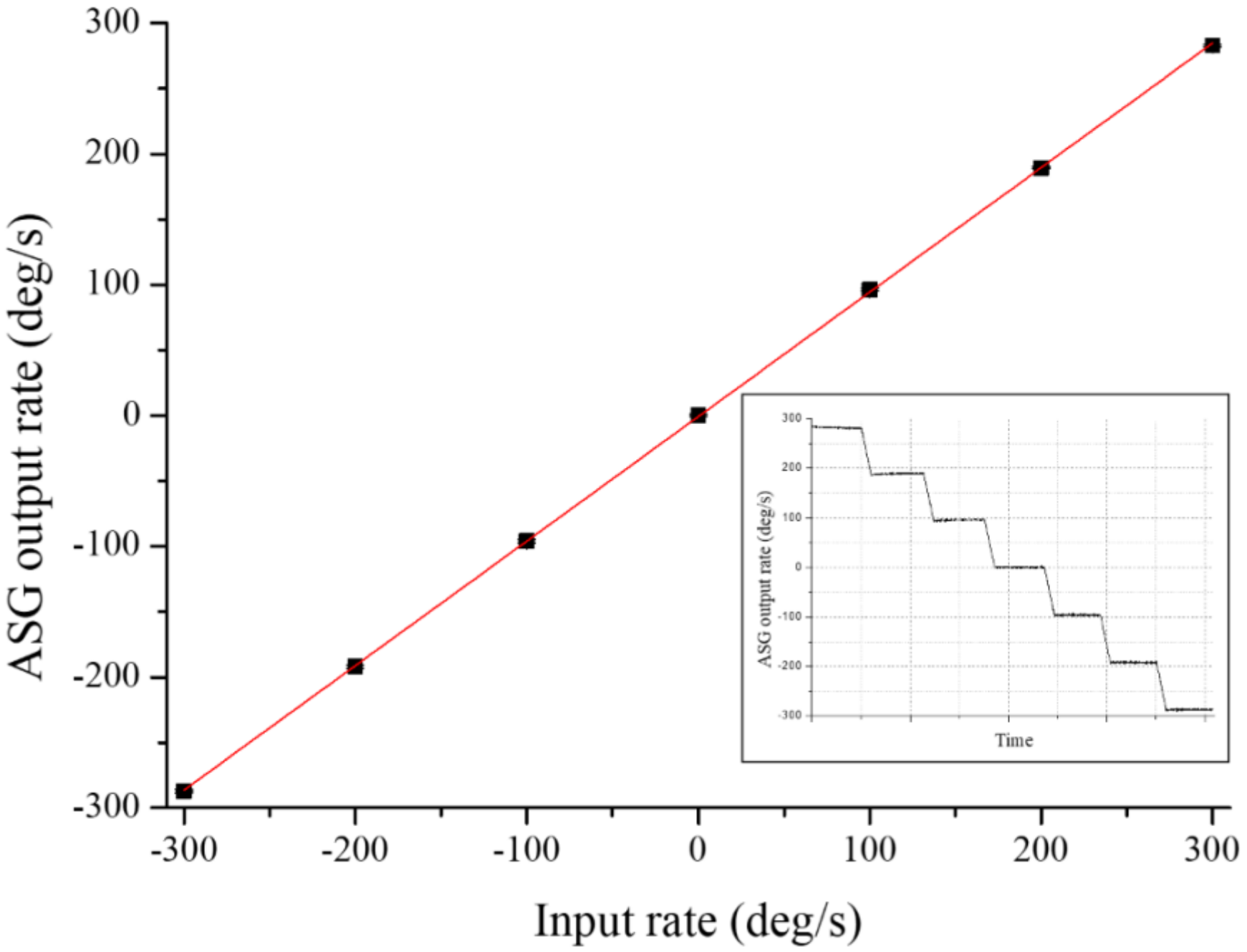

Figure 6. Measured ASG output rate as a function of the applied input rotation rate. A linear fit to the data yields a scale factor of $0.9516 \pm 0.0026$. The inset shows the time-domain response of the ASG to stepwise input rates from +300 deg/s to −300 deg/s.

The scale factor of the ASG was evaluated using a rate table [33]. Input rotation rates ranging from +300 deg/s to −300 deg/s were sequentially applied in increments of 100 deg/s, as shown in the inset of Fig. 6. The ASG output followed each stepwise change in the applied rotation rate and reached a stable level at each input condition. The steady-state output values were used for the scale-factor analysis. Figure 6 shows the measured ASG output as a function of the applied rotation rate. The output changes consistently with the input rate for both positive and negative rotations. A linear fit to the measured data yields a scale factor of $0.9516 \pm 0.0026$. This result confirms the bidirectional response of the ASG and its consistent sensitivity over the input rates examined in this experiment.

## 4. Conclusion

In this work, we developed and evaluated a compact atom spin gyroscope based on an $^{87}Rb$-$^{129}Xe$-$^{131}Xe$ vapor cell. The laser sources, optical components, atomic vapor cell, FPCB-based magnetic-field coils, heaters, photodetection system, and two-layer magnetic shield were integrated into a sensor head with a volume of 93 $cm^3$. The magnetic shield provided an attenuation of approximately 100 dB. The accompanying DSP/FPGA-based electronics implemented laser and cell-temperature control, magnetic-field generation and stabilization, Xe-signal demodulation, and phase tracking. The system produced the gyroscope output at 500 Hz while stabilizing the bias magnetic field through a separate feedback loop operating at 100 Hz.

The minimum measured Allan deviation was 0.023°/h at an averaging time of 16,000 s. A rate-table measurement using input rotation rates from -300 deg/s to 300 deg/s yielded a scale factor of $0.9516 \pm 0.0026$ and confirmed consistent responses for both rotation directions. These results demonstrate the feasibility of integrating the optical, atomic, magnetic, electronic, and signal-processing components required for an atom spin gyroscope into a compact platform. Further improvements in optical signal-to-noise ratio, magnetic-field and temperature stabilization, and phase-tracking performance are expected to improve the short- and long-term stability of the system. Longer-duration measurements will also be required to reliably identify the angle random walk and bias-instability characteristics.

**Funding.** Agency for Defense Development (ADD)

**Disclosures.** The authors declare no conflicts of interest.

**Data availability.** Data underlying the results presented in this paper are not publicly available at this time but may be obtained from the authors upon reasonable request.

## References

1. V. M. N. Passaro, A. Cuccovillo, L. Vaiani, M. Carlo, and C. E. Campanella, “Gyroscope Technology and Applications: A Review in the Industrial Perspective,” Sensors **17**, 2284 (2017)
2. J. Watson, “MEMS GYROSCOPE PROVIDES PRECISION INERTIAL SENSING IN HARSH, HIGH TEMPERATURE ENVIRONMENTS,” Analog Devices, Inc., Tech. Article. March (2016)
3. N. El-Sheimy and A. Youssef, “Inertial sensor technologies for navigation applications: state of the art and future trends,” Satell. Navig. **1**, 2 (2020)
4. NORTHROP GRUMMAN, “G-2000 Gyroscope Inertial Product Family,” Data Sheet DS-548-JDK-0521, Jun (2021)
5. D. Titterton and J. Weston, “Strapdown Inertial Navigation Technology,” 2nd ed., The Institute of Engineering and Technology (IET), London, UK (2004)
6. F. Delhaye, “HRG by SAFRAN: The game-changing technology,” 2018 IEEE International Symposium on Inertial Sensors and Systems, 1-4 (2018)

7. Honeywell Aerospace, “GG1320AN Digital Laser Gyro,” Product Brochure (Honeywell International Inc., Phoenix, AZ)
8. FIBERPRO, “FI 200C Inertial Measurement Unit (IMU) Datasheet,” LEA-FI200C-03 (FIBERPRO, Daejeon, Korea)
9. T. L. Gustavson, P. Bouyer, and M. A. Kasevich, “Precision Rotation Measurements with an Atom Interferometer Gyroscope,” Phys. Rev. Lett. **78**, 2046 (1997)
10. D. S. Durfee, Y. K. Shaham, and M. A. Kasevich, “Long-Term Stability of an Area-Reversible Atom-Interferometer Sagnac Gyroscope,” Phys. Rev. Lett. **97**, 240801 (2006)
11. T. W. Kornack, R. K. Ghosh, and M. V. Romalis, “Nuclear Spin Gyroscope Based on an Atom Comagnetometer,” Phys. Rev. Lett. **95**, 230801 (2005)
12. T. G. Walker and M. S. Larsen, “Spin-Exchange-Pumped NMR Gyros,” *Advances in Atomic, Molecular, and Optical Physics*. **65**, 373-401 (2016)
13. J. Li, X. Chen, D. Zhang, W. Wang, Y. Zhou, M. He, J. Fang, C. He, J. Jiang, H. Sun, Q. Chen, L. Qin, X. Li, Y. Wang, X. Zhang, J. Zhong, R. Li, M. An, L. Zhang, S. Wang, Z. Li, J. Wang, and M. Zhan, “Realization of a cold atom gyroscope,” Natl Sci. Rev. 12, nwaf012 (2025)
14. F. Bloch, “Nuclear Induction,” Phys. Rev. 70, 460-474 (1946)
15. V. G. Peshekhonov, “The Outlook for Gyroscopy,” Gyroscopy and Navigation. **11**, 193-197 (2020)
16. M. Larsen and M. Bulatowicz, “Nuclear Magnetic Resonance Gyroscope,” IEEE International Frequency Control Symposium, 1-5 (2012)
17. I. K. Kominis, T. W. Kornack, J. C. Allred, and M. V. Romalis, “A subfemtotesla multichannel atomic magnetometer,” Nature. **422** 596-599 (2003)
18. M. Romalis and T. Kornack, “Chip-Scale Combinatorial Atomic Navigator (C-SCAN) Low Drift Nuclear Spin Gyroscope,” Air Force Research Laboratory Technical Report No. AFRL-RY-WP-TR-2017-0199, Wright-Patterson Air Force Base, OH (2018)
19. A. Korver, D. Thrasher, M. Bulatowicz, and T. G. Walker, “Synchronous Spin-Exchange Optical Pumping,” Phys. Rev. Lett. **115**, 253001 (2015)
20. S. S. Sorensen, D. A. Thrasher and T. G. Walker, “A Synchronous Spin-Exchange Optically Pumped NMR-Gyroscope,” Appl. Sci. **10**, 7099 (2020)
21. K. Zhang, N. Zhao, and Y-H. Wang, “Closed-loop Nuclear Magnetic Resonance Gyroscope Based on Rb-Xe,” Sci. Rep. **10**, 2258 (2020)
22. H. Pei, W. Quan, L. Yuan, Z. Cai, Z. Wu, W. Fan, and L. Duan, “Real-Time In Situ Quantum Feedback Control of Electron Spin in Atomic Spin Gyroscopes,” IEEE Trans. Instrum. Meas. **73**, 1500109 (2024)
23. D. Meyer and M. Larsen, “Nuclear magnetic resonance gyro for inertial navigation,” Gyroscopy Navig. **5**, 75-82 (2014)
24. S. H. Yim, D.-Y. Lee, S. Lee, and M. M. Kim, “Experimental setup to fabricate Rb-Xe gas cells for atom spin gyroscopes,” AIP Adv. **12**, 015025 (2022)
25. S. H. Yim, Z. Kim, S. Lee, T. H. Kim, and K. M. Shim, “Note: Double-layered polyimide film heater with low magnetic field generation,” Rev. Sci. Instrum. **89**, 116102 (2018)
26. H. Yu and S. Lee, “Miniaturizing coil system for uniform magnetic field in atom spin gyroscope by using natural selection algorithm,” AIP Adv. **15**, 045104 (2025)
27. T. G. Walker and W. Happer, “Spin-exchange optical pumping of noble-gas nuclei,” Rev. Mod. Phys. **69**, 629 (1997)
28. Z. Li, R. T. Wakai, and T. G. Walker, “Parametric modulation of an atomic magnetometer,” Appl. Phys. Lett. **89**, 134105 (2006)
29. B. C. Grover, “Noble-Gas NMR Detection through Noble-Gas-Rubidium Hyperfine Contact Interaction,” Phys. Rev. Lett. **40**, 391 (1978)
30. W. Happer and B. S. Mathur, “Off-Resonant Light as a Probe of Optically Pumped Alkali Vapors,” Phys. Rev. Lett. **18**, 577 (1967)
31. S. Lee, S. H. Yim, T. H. Kim, Z. Kim, and K. Shim, “Lock-in-detection in $^{87}Rb$-$^{129}Xe$/$^{131}Xe$ atom spin gyroscopes,” J. Phys. B: At. Mol. Opt. Phys. **53**, 035502 (2020)
32. S. Lee, D. Y. Lee, K. M. Shim, and S. H. Yim, “Performance comparison between $^{87}Rb$-natural Xe-$N_2$ and $^{87}Rb$-$^{129}Xe$-$^{131}Xe$-$N_2$ atom spin gyroscopes,” J. Korean Phys. Soc. **78**, 203-209 (2021)
33. H. Yu, M. W. Park, S. W. Choi, S. Lee, and S. H. Yim, “Measuring scale factor of atomic spin gyroscope and closed-loop operation,” AIP Adv. **10**, 075209 (2020)